%% file: main.tex
\documentclass[aps,twocolumn,preprintnumbers]{revtex4}

\usepackage{graphicx}  
\usepackage{subfigure}
\usepackage{multirow}
\usepackage{dsfont}

\usepackage{euscript}
\usepackage{fancyhdr}
\usepackage{longtable}
\usepackage{parskip}
\usepackage[T1]{fontenc}
\usepackage{dcolumn}   
\graphicspath{{Images/}}
\usepackage{bm}        
\usepackage{amsfonts}  
\usepackage{amsmath}   
\usepackage{amssymb}   
\usepackage{xcolor}
\usepackage{mathrsfs}
\usepackage{relsize}
\usepackage{hyperref}
\usepackage{mathtools}
\usepackage{natbib}
\usepackage{lipsum}
\usepackage{amsmath,dsfont}
\usepackage{tikz}
\usetikzlibrary{arrows.meta,decorations.markings,decorations.pathmorphing,
                decorations.pathreplacing,intersections,patterns}

\begin{document}

\title{Spacetime statistical mechanics}

\author{Mia Stamatova and Vlatko Vedral}

\affiliation {Clarendon Laboratory, University of Oxford, Parks Road, Oxford OX1 3PU, United Kingdom}

\date{\today}

\begin{abstract}
Statistical mechanics can be formulated as a theory of inference, in which the thermal state is the least biased state consistent with what is known—the state of maximum entropy. This inference concerns a single time, and the law by which a system evolves must be supplied separately. Pseudo-density matrices extend the quantum state across time, encoding temporal correlations just as density matrices encode correlations in space, but, unlike them, admit negative eigenvalues. Since such states encode both the state at each time and the evolution between them, they offer a natural setting in which to ask whether the dynamics, too, can be inferred. Here we show that it can, through two complementary principles. The entropy fixes the state at each time but does not single out the evolution, which is selected instead by the negativity: it is maximal exactly when the environment acquires no record of the system, that is, for unitary evolution. Together with energy conservation, invariance under time translation and the independence of non-interacting systems, this yields the Schr\"odinger equation. The same requirements imply that decoherence can be inferred only from information about the environment, and that temperature corresponds to imaginary time, as in the Wick rotation, only for the inferred dynamics. The quantum law of motion, like the thermal state, can thus be inferred rather than postulated, placing equilibrium and dynamics within a single framework of statistical inference.
\end{abstract}

\maketitle 

\section{Introduction}
Statistical mechanics is usually presented as a consequence of dynamics: a system in contact with a reservoir, or one that explores its phase space ergodically, is driven towards the Gibbs state. Jaynes presented a different account \cite{jaynes1957a, jaynes1957b}, formulating equilibrium statistical mechanics as a problem of inference, in which the Gibbs state follows from known macroscopic constraints on the system, rather than from how the system evolves. The Gibbs state is thus the least biased description of a system, consistent with the given constraints.

Consider a system with a $d$-dimensional Hilbert space. A complete description would require a density matrix $\rho$, specified by $d^2 -1$ real parameters. However, in practice, we typically know the expectation values of a small number of observables
\begin{equation}
    \operatorname{Tr}(\rho  F_k) = \langle F_k\rangle, \qquad k = 1, \dots, m,
\end{equation}
such as the mean energy or the mean particle number. Unless $m = d^2 -1$, Eq.~(1) is satisfied by a continuum of density matrices and the state must be fixed by an additional principle. In Jaynes’ formulation, this principle is the maximisation of the von Neumann entropy, $S(\rho) = -\operatorname{Tr}\rho \log \rho$. Any state of lower entropy would contain structure that the constraints do not demand, and so would represent an assumption we have no grounds to make. The choice to maximise entropy is justified by its uniqueness, as the only functional whose maximisation introduces no correlations beyond those imposed \cite{shannon1948, shorejohnson1980}, and by Boltzmann’s counting argument, as it corresponds to the largest number of microscopic configurations compatible with the constraints.

We now briefly outline the maximisation of $S(\rho)$ over Hermitian operators $\rho$, subject to the constraints given in Eq.~(1) and normalisation, $\operatorname{Tr}\rho = 1$. Introducing Lagrange multipliers $\lambda_0$ and $\beta_k$, the quantity to be made stationary is
\begin{equation}
    \mathcal{L} = S(\rho) - \lambda_0 \big(\mathrm{Tr}\,\rho-1\big) - \sum_k \beta_k\big(\mathrm{Tr}\,\rho F_k-\langle F_k\rangle\big).
\end{equation}
To vary the entropy we use the following identity. For any differentiable function $f$ and any Hermitian $X$
\begin{equation}
  \frac{d}{d\varepsilon}\mathrm{Tr}\,f(\rho+\varepsilon X)\Big|_{\varepsilon=0} =\mathrm{Tr}\big[f'(\rho)\,X\big],
\end{equation}
which follows from cyclicity of the trace and holds even when $X$ and $\rho$ do not commute. With $f(x)=x\log x$ and $f'(x)=\log x+1$, the variation of $\mathcal L$ is
\begin{equation}
\delta\mathcal{L}=-\mathrm{Tr}\Big[\delta\rho\Big(\log\rho+1+\lambda_0 +\sum_k\beta_kF_k\Big)\Big].
\end{equation}
This must vanish for every Hermitian $\delta \rho$, so we set the operator in brackets to zero to give
\begin{equation}
    \log \rho = - (1+ \lambda_0) \mathds{1} - \sum_k\beta_k F_k.
\end{equation}
Exponentiating and fixing $\lambda_0$ by normalisation gives the least biased compatible state
\begin{equation}
  \rho_\star=\frac{e^{-\sum_k\beta_kF_k}}{Z},\qquad
  Z=\mathrm{Tr}\,e^{-\sum_k\beta_kF_k},
\end{equation}
which we recognise as the familiar Gibbs state.

Note that although positivity is not imposed, the exponential form makes the solution positive automatically, whether or not the $F_k$ commute. Also, since $\log \rho_\star$ is a linear combination of the constrained observables, $-\operatorname{Tr}\rho \log \rho_\star$ is fixed by the constraints and equals $S(\rho_\star)$ for every admissible $\rho$; any such $\rho$ therefore has entropy lower than $S(\rho_\star)$ by $D(\rho|\rho_\star)>0$ \cite{klein1931} and is the unique global maximum. We will later return to this point when extending the formalism to spacetime states.

The multipliers are fixed by $\langle F_k\rangle=-\partial_{\beta_k}\log Z$, and constraining the energy yields the canonical ensemble. Inference thus accounts for thermodynamics, but it leaves the dynamics undetermined. A density matrix describes measurements at a single instant, so the constraints can only fix expectation values at that instant, and the Hamiltonian connecting one instant to the next must be assumed. To infer dynamics, the constraints must act on correlations between different times. 

In this work, we extend Jaynes' formulation to spacetime states, using the pseudo-density matrix (PDM) formalism and its spacetime entropy. The entropy fixes the states at each time but does not single out the evolution between them, since eigenvalues of opposite sign cancel in it; the mutual information in time fails for the same reason, and maximising either quantity over genuine processes favours decoherence. We show that the negativity of the PDM, which measures how far correlations across time exceed those possible in space, does single out the evolution: it is maximal if and only if the evolution is unitary, that is, when the environment acquires no record of the system. Inference across time therefore rests on two principles, with maximal negativity selecting the dynamics and maximum entropy, which for unitary processes reduces exactly to Jaynes' principle, selecting the state. Over many times, maximal negativity makes the evolution Markovian, so that the inferred evolutions compose, and with energy conservation, invariance under time translation and the independence of non-interacting systems they form the group $e^{-iHt/\hbar}$. The Schrödinger equation then follows from inference rather than being postulated. We illustrate these results with the double-slit experiment and the harmonic oscillator.

\section{Background}
Jaynes’ construction requires both a space of states, on which the constraints are imposed, and an entropy, which is maximised over that space–both of which, have thus far been restricted to a single instance in time.

The PDM formalism provides the space of states, generalizing the density matrix to describe quantum systems evolving across both space and time  \cite{fjv2015, horsman2017, zhao2018, fullwood2022, liu2023}. Unlike the ordinary density matrix, which encodes spatial correlations at a fixed instant, the PDM incorporates temporal sequences of measurements, allowing it to represent the behaviour of a system across multiple points in time. This approach stems from viewing the density matrix not just as a statistical mixture of pure states, but as an object defined by the expectation values of Pauli operator combinations. Formally, for a two-qubit state it is expressed as 
\begin{equation}
    R_{AB} = \frac{1}{4} \sum_{i,j = 0}^{3} \langle \sigma_i,\sigma_{j}\rangle \sigma_i \otimes \sigma_{j},
\end{equation}
where $\langle \sigma_i,\sigma_{j}\rangle$ is the expectation value for the product of a set of Pauli measurements \cite{fjv2015}. Note that, although defined in terms of qubits, the framework is extendable to quantum systems of any dimension by embedding the system within a qubit Hilbert space and limiting its dynamics to the relevant subspace. An equivalent expression for an initial state $\rho_A$ and channel $\mathcal{E}$ is
\begin{equation}
    R_{AB} = \frac{1}{2}\{ \rho_A \otimes \mathds{1}_B, \mathcal{J}[\mathcal{E}] \}, \quad \mathcal{J}[\mathcal{E}] = \sum_{i,j} |i\rangle \langle j | \otimes \mathcal{E}(|j\rangle \langle i |).
\end{equation}
Here $\mathcal{J}[\mathcal{E}]$ is the partial transpose of the Choi matrix of $\mathcal{E}$ \cite{choi1975, jamiolkowski1972}. The PDM thus depends on both the initial state and the dynamics, and the construction extends recursively to $n$ times. We note that while the PDM shares most of the properties of a density matrix (it is Hermitian, has unit trace, and its marginals are the states at each time i.e. $\operatorname{Tr}_B R_{AB} = \rho_A$ and $\operatorname{Tr}_A R_{AB} = \mathcal{E}(\rho_A)$), it need not be positive semidefinite. Its negative eigenvalues signal correlations that no pair of systems at a single time could exhibit, and are thus a signature of temporal rather than spatial structure.

The simplest example is trivial evolution, $\mathcal E=\mathrm{id}$, with $\rho = 1/2$. Every Pauli measurement then yields the same outcome at both times, so $\langle \sigma_i, \sigma_i \rangle =1$ for all $i$, and 
\begin{equation}
    R_{AB} = \frac{1}{4}(\mathds{1} \otimes\mathds{1} + \sigma_x \otimes \sigma_x + \sigma_y \otimes \sigma_y + \sigma_z \otimes \sigma_z) = \frac{1}{2}\text{SWAP},
\end{equation}
with eigenvalues $\{ \frac{1}{2}, \frac{1}{2}, \frac{1}{2}, \frac{-1}{2}\}$. Perfect correlation in all three Pauli bases is impossible for two qubits in space, so these correlations are possible only in time, with the negative eigenvalue being the signature of this.

The total weight of the negative eigenvalues defines the negativity,
\begin{equation}
    \mathcal{N} = \sum_{\lambda_i < 0} |\lambda_i| = \frac{1}{2}(\operatorname{Tr}|R| - 1),
\end{equation}
which vanishes for every PDM that could equally describe two systems at a single time. A nonzero value therefore certifies that the correlations are genuinely temporal, a witness of causal influence between the two times. It is bounded by $(d-1)/2$, and, as we will show later, the bound is attained only by unitary evolution.

It remains to define an entropy on this space. The von Neumann entropy, $-\operatorname{Tr}\rho \log \rho$, isn't defined when $R$ has negative eigenvalues; instead, we adopt its Hermitian extension, which we refer to as the \textit{spacetime entropy}
\begin{equation}
    S(R) = -\operatorname{Tr}R \log |R| = \sum_i g(\lambda_i), \quad g(\lambda) = -\lambda \log |\lambda|,
\end{equation}
with $g(0) = 0$. We motivate this choice by noting that it extends the Shannon–von Neumann construction of mutual information to the temporal domain \cite{fwpv2024}, and that it is the unique unitarily invariant, strongly additive extension \cite{fy2026} of the von Neumann entropy to Hermitian operators with spectra in $[-1,1]$–a range that includes every PDM. The mutual information in time is then defined as in the spatial case,
\begin{equation}
    I(A:B) = S(R_A) + S(R_B) - S(R_{AB}).
\end{equation}
For $R \geq 0$, the spacetime entropy reduces to the von Neumann entropy. Note, however, that negative eigenvalues, when present, decrease the entropy, allowing the mutual information in time to exceed its spatial bounds, and a $\pm \lambda$ pair leaves the entropy unchanged, as illustrated by the identity channel example above. In that case, $S(R_{AB}) = S(\rho) = 1$ bit, independent of the negative eigenvalue. For an input diagonal in the dephasing basis, both unitary evolution and complete dephasing leave $S(R_{AB}) = S(\rho)$, so the spacetime entropy cannot distinguish coherent evolution from the complete loss of coherence. The blindness to the sign structure of a PDM is the property that will separate statistics from dynamics in what follows. With a state space and an entropy in place, we can now ask which features of a process inference is able to determine.

\section{A variational problem}
\begin{figure*}
  \centering
  \input{decoherence-channel.tikz}
  \caption{The double slit as a two-time process. A source prepares the path qubit in $\rho=\tfrac12(\mathds 1+r\sigma_x)$, incoherent for $r=0$ and coherent for $r>0$. Between the slit plane $A$, at time $t_A$, and the screen $B$, at $t_B$, each path $|0\rangle$ or $|1\rangle$ leaves the environment in the state $|e_0\rangle$ or $|e_1\rangle$, with overlap $\langle e_0|e_1\rangle=\mu$, so that the path undergoes the dephasing channel $\mathcal E_\mu$. Here $\sigma_z$ distinguishes the paths and $\sigma_x$ measures their interference. Every channel preserves the path, $\langle\sigma_z,\sigma_z\rangle=1$, and $\mu$ is the fraction of coherence transmitted, from a complete which-path measurement at $\mu=0$ to unitary propagation at $\mu=1$.}
  \label{fig:channel}
\end{figure*}
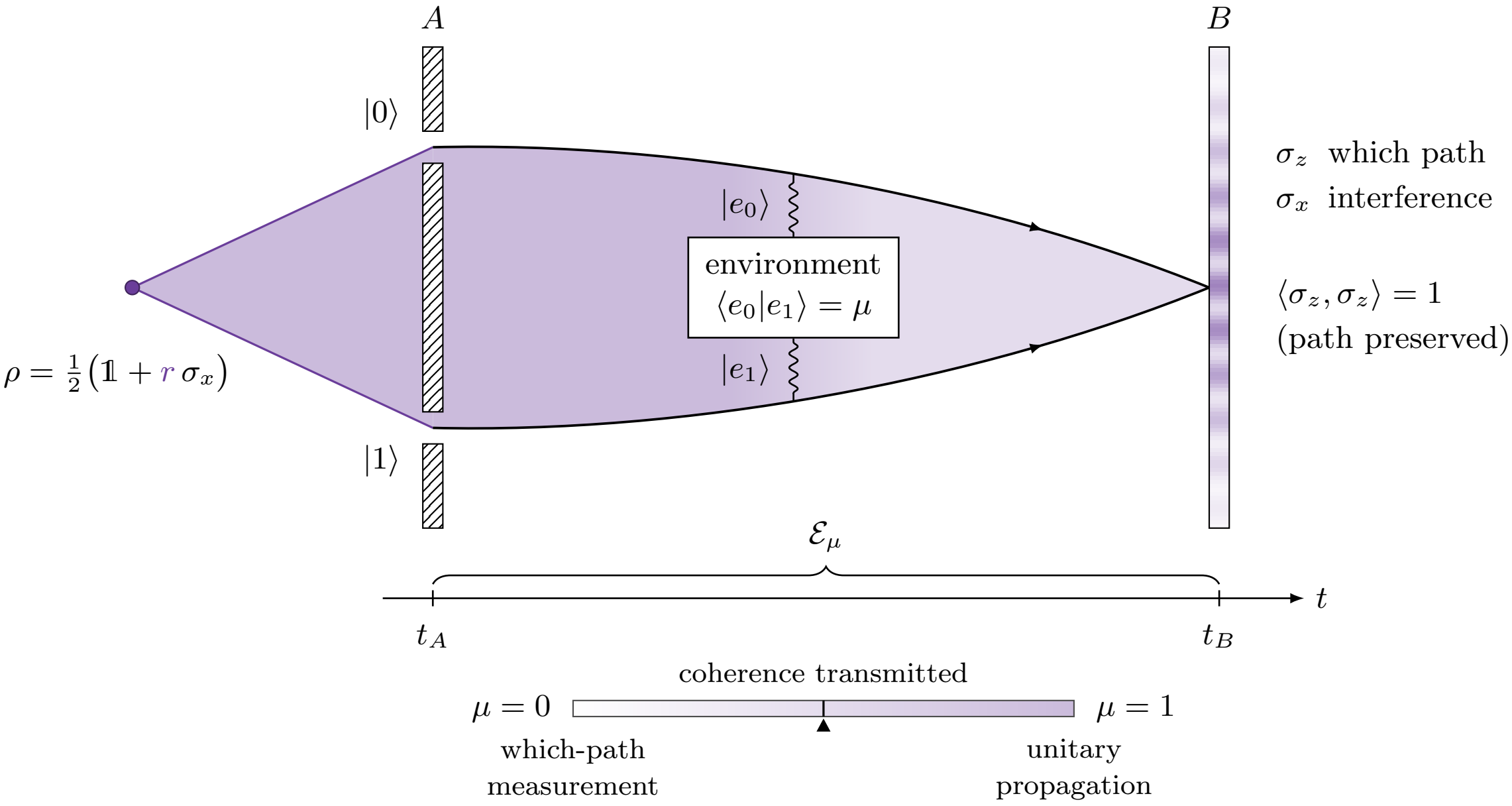
We now suppose that our knowledge of the system concerns not its state at one instant, but its correlations with itself at different times. Each such correlation is the expectation value of a Hermitian operator $F_k$ acting on the space of the PDM. In the spirit of Jaynes, we first consider the most direct extension, maximising the spacetime entropy over unit-trace Hermitian operators consistent with these correlations,
\begin{equation}
  \max_R\,S(R)\quad\text{subject to}\quad \mathrm{Tr}\,R=1,\qquad \mathrm{Tr}(RF_k)=f_k .
\end{equation}
The problem is formally identical to Jaynes', except that the $f_k$ may now relate different times and so constrain the dynamics as well as the state. Unlike Jaynes' problem, however, it is posed over all unit-trace Hermitian operators, of which the PDMs, $R=\tfrac12\{\rho\otimes\mathds 1,J[\mathcal E]\}$, form only a non-convex subset; we return to this below. We solve it as before, by finding the stationary points of the entropy under the constraints. The only difference is that $R$ may have negative eigenvalues, so we must check that the variation of $S(R)$ is still well defined. Since $g'(\lambda)=-\log|\lambda|-1$ for either sign of $\lambda$, we may use Eq.~(3) to obtain the first variation in entropy $\delta S=-\mathrm{Tr}[(\log|R|+1)\,\delta R]$, provided $R$ has no zero eigenvalues. Introducing multipliers $\lambda_0$ and $\beta_k$ as before, stationarity requires
\begin{equation}
  \log|R_\star|=-\lambda_0\mathds{1}-\sum_k\beta_kF_k .
\end{equation}
This fixes the magnitudes of the eigenvalues but not their signs. Writing $R_\star=\Gamma|R_\star|$, with $\Gamma=\mathrm{sgn}\,R_\star$, gives the signed Gibbs state
\begin{equation}
  R_\star=\frac{1}{Z}\,\Gamma\,e^{-\sum_k\beta_kF_k},\qquad 
  Z=\mathrm{Tr}\big[\Gamma\,e^{-\sum_k\beta_kF_k}\big].
\end{equation}
As before, the Boltzmann weight carries the thermodynamic content. The sign operator $\Gamma$, with $\Gamma^2=\mathds{1}$, commutes with the Boltzmann weight but is otherwise unconstrained by stationarity. We show in Sec.~IV that, at maximal negativity, it carries the dynamics.

In Jaynes' case, two properties guarantee that the stationary point is the unique maximum: the constraints fix $-\mathrm{Tr}\,\rho\log\rho_\star$, and the entropy difference between $\rho_\star$ and any other admissible state is then a relative entropy, and hence positive. The first carries over to PDMs. Since $\log|R_\star|$ is a linear combination of $\mathds 1$ and the $F_k$, $-\mathrm{Tr}\,R\log|R_\star|=S(R_\star)$ for every admissible $R$, and hence
\begin{equation}
  S(R_\star)-S(R)=\mathrm{Tr}\,R\big(\log|R|-\log|R_\star|\big).
\end{equation}
The second does not, and this difference is a relative entropy only for positive operators, which for PDMs can hence be negative. This follows from $g''(\lambda)=-1/\lambda$, which changes sign with $\lambda$. The entropy is concave in the positive eigenvalues and convex in the negative ones, so it increases when positive weight is spread and when negative weight is concentrated. A stationary point need not then be a maximum: with two or more negative eigenvalues, which unitary evolution always has for $d\ge3$, the stationary points are generically saddle points.

Formally, the thermodynamic relations survive unchanged. Since $\mathrm{Tr}\,R_\star=1$ and $\mathrm{Tr}(R_\star F_k)=f_k$,
\begin{equation}
  S(R_\star)=\log Z+\sum_k\beta_kf_k,\qquad 
  \frac{\partial\log Z}{\partial\beta_k}\bigg|_\Gamma=-f_k ,
\end{equation}
so the entropy is again the Legendre transform of $\log Z$. The properties that relied on positivity, however, are lost. The partition function is now the difference of contributions from the two eigenspaces $\Pi_\pm$ of $\Gamma$,
\begin{equation}
  Z=Z_+-Z_-,\qquad Z_\pm=\mathrm{Tr}\big[\Pi_\pm e^{-\sum_k\beta_kF_k}\big],
\end{equation}
whose average sign is $(Z_+-Z_-)/(Z_++Z_-)=1/(1+2\mathcal N)$, and the susceptibilities, now covariances with respect to a signed weight, need not be positive. Ordinary statistical mechanics is recovered exactly when $\Gamma=\mathds{1}$. At a single time, positivity requires $\Gamma = \mathds{1}$, recovering the state $\rho_\star$ from Eq.~(6). At two times, the same condition describes processes whose correlations across time could equally be reproduced by two systems at a single instant.

Since the entropy is convex in the negative eigenvalues, it alone does not bound the problem. Indeed, without a bound on the spectrum, $S$ is unbounded above already at $d=3$, so that entropy alone would always favour a larger negativity. The negativity must therefore be constrained, and since it is fixed by the outcomes of sequential measurements, it can be treated as a measured quantity. Imposing $\mathrm{Tr}|R|=1+2\mathcal N$ with multiplier $\nu$, and using $\delta\,\mathrm{Tr}|R|=\mathrm{Tr}(\Gamma\,\delta R)$, gives
\begin{align}
& R_\star=\frac{1}{Z_\nu}\big(e^{\nu}\Pi_+-e^{-\nu}\Pi_-\big)e^{-\sum_k\beta_kF_k}, \quad \text{where }\\
  &Z_\nu=e^{\nu}Z_+-e^{-\nu}Z_- ,    
\end{align}

with conjugate relations
\begin{equation}
  \frac{\partial\log Z_\nu}{\partial\nu}=1+2\mathcal N,\qquad 
  \frac{\partial S}{\partial\mathcal N}=-2\nu.
\end{equation}
The negativity thus enters as a charge, with $\nu$ as its chemical potential: $\nu\to+\infty$ suppresses the negative sector and returns ordinary statistical mechanics; $\nu=0$ recovers Eq.~(15); and decreasing $\nu$ increases the weight of the negative sector. This increase, however, soon carries the solution out of the set of PDMs: for example, for a thermal state, any $\nu<0$ assigns negative weight to transitions between levels, which no PDM can have. Physically, what $\beta$ is to energy, $\nu$ is to negativity. Unlike the other constraints, $\mathrm{Tr}|R|$ is not linear in $R$. Its conjugate observable is $\Gamma$ itself, which must therefore be determined self-consistently.

Constraining the negativity does not, however, make these solutions physical, and the signed Gibbs operators of Eqs.~(15) and~(19) remain only formal stationary points. Besides being generically saddle points, they need not be PDMs, and even when they are, they need not describe the intended dynamics: for a thermal state constrained by $H\otimes\mathds 1$ and $\mathds 1\otimes H$, Eq.~(15) with $\Gamma=J[U]$ is the PDM of a dephasing channel rather than of the unitary $U$. The inference must therefore be carried out over genuine PDMs. There, maximising the entropy is well posed, since the PDMs form a compact set, but it is either indifferent to the dynamics or favours noise: as the double slit will show, it cannot distinguish unitary propagation from complete decoherence for an incoherent source, and for a coherent source it favours decoherence (see Appendix~C).

What survives is the division that the signed Gibbs form suggests. The Boltzmann weight, fixed by the entropy, describes the system at each of the two times; the sign, to which the entropy is insensitive, describes how it evolves between them. We therefore adopt two principles, each acting on the part of the PDM it can see. The first is maximal negativity: among the processes compatible with what is known, we infer the one whose negativity is largest. This is the least committal assumption about the environment, since any smaller value posits an environment that records the system (see Appendix~B). The second is maximum entropy: for every unitary process, the PDM has the spectrum
$\{p_n\}\cup\{\pm\tfrac12(p_n+p_m)\}_{n<m}$, with $p_n$ the eigenvalues of $\rho$, so that $S(R)=S(\rho)$, and maximising the entropy reduces exactly to Jaynes' problem. Applied in this order, the two principles yield a thermal state evolving unitarily; the order matters, since maximising the entropy first would favour decoherence. How dynamics emerges thus comes down to whether maximal negativity selects unitary evolution, and is the question we next address.

\section{The emergence of dynamics}
We address this question with the double-slit experiment, the simplest setting in which a process, rather than a state, is the object of interest. Between the slits and the screen, the particle either propagates coherently, preserving the phase relation between the two paths, or becomes correlated with an environment that acquires information about the path taken. The two cases differ only in their dynamics, and so provide a direct test of whether the dynamics can be inferred.

We represent the path by a qubit, with $|0\rangle$ and $|1\rangle$ denoting passage through the two slits, so that $\sigma_z$ is the which-path observable and $\sigma_x$ the interference observable. Let $A$ denote the particle at the slit plane and $B$ the particle at the screen. We require only that the propagation preserve the path, such that $\langle \sigma_z, \sigma_z \rangle = 1$. A natural family \footnote{Up to a relative phase between the paths, which leaves every spectral quantity unchanged, these are all the path-preserving channels.} of processes satisfying this leaves the environment in the state $|e_0\rangle$ or $|e_1\rangle$, according to the path taken, with $\langle e_0|e_1\rangle = \mu$. Tracing out the environment gives the dephasing channel
\begin{equation}
    \mathcal{E_\mu}(X) = K_1 X K^\dagger_1 + K_2 X K^\dagger_2,
\end{equation}
with Kraus operators $K_1 = \sqrt{\frac{1+\mu}{2}}\mathds{1}$ and $K_2 = \sqrt{\frac{1-\mu}{2}}\sigma_z$. The channel leaves $\sigma_z$ unchanged and multiplies $\sigma_x$ and $\sigma_y$ by $\mu$. The parameter $\mu$ is therefore the fraction of coherence that survives, and the limits $\mu = 0$ and $\mu = 1$ respectively correspond to a complete which-path measurement and unitary propagation. We note that every member of the channel family transmits the path perfectly, differing only in the coherence they transmit; the question we investigate here is whether a Jaynesian inference principle, constrained by $\langle \sigma_z, \sigma_z \rangle = 1$ alone, can select unitary propagation.

We take the source to be incoherent, $\rho=\mathds 1/2$, so that the state at the screen is $\mathds 1/2$ for every $\mu$. The PDM representing this process is
\begin{equation}
  R=\tfrac14\big[\mathds 1\otimes\mathds 1+\mu\,(\sigma_x\otimes\sigma_x+\sigma_y\otimes\sigma_y)
  +\sigma_z\otimes\sigma_z\big],
\end{equation}
with eigenvalues $\{\tfrac12,\tfrac12,\tfrac\mu2,-\tfrac\mu2\}$, so 
that the negativity is $\mathcal{N} = \frac{\mu}{2}$. Since $\mu$ ranges from 0 to 1, negativity captures the full range of coherence transmitted by the channel - a property of the dynamics, even when the input has no coherence and no fringes appear on the screen. The negativity can register this because a PDM encodes the correlations between the two times for every measurement that could be made at the slits, not just the state that was sent. A measurement of $\sigma_x$ at the slits would prepare $|+\rangle$ or $|-\rangle$, each producing fringes of visibility $\mu$ that cancel in the incoherent mixture. The two-time correlation $\langle \sigma_x, \sigma_x \rangle = \mu$ and hence the negativity, retains them. The Bell states $\Phi^\pm$, in which the path is the same at both times, each carry eigenvalue $\frac{1}{2}$ for every channel. Since the path is unchanged, the states $\Psi^\pm$ must have zero total weight. Coherence splits this into $\frac{\mu}{2}$ and $\frac{-\mu}{2}$. The channel is therefore encoded solely in the sign structure of the spectrum.

The entropy, in comparison, is structurally unable to detect this sign structure. Because $-\lambda\log|\lambda|$ is odd, the pair $\pm\mu/2$ cancels, and both the entropy and the mutual information equal 1 bit for every value of $\mu$. The entropy therefore cannot distinguish a which-path measurement from unitary propagation. The mutual information fails for a similar reason. 
It measures the path information carried from the slits to the screen, which the constraint already fixes at one bit, and is independent of coherence. Recovering the channel therefore requires a quantity sensitive to sign, of which the negativity is the most natural. It vanishes on every ordinary spatial state, so it responds only to correlations that no system at a single time can produce, which are exactly those that characterise a process. It also takes the same value, $(d-1)/2$, for every unitary evolution and every initial state (as shown in Appendix~A), so it can fix the dynamics without competing with the entropy, which on unitary processes reduces to $S(\rho)$ and fixes the state.

The negativity also has a direct physical interpretation. Two qubits in space that are perfectly correlated in $\sigma_z$ can have no singlet weight, which requires $\langle\sigma_x\otimes\sigma_x\rangle=-\langle\sigma_y\otimes\sigma_y\rangle$. A coherently propagating particle has both correlators equal to $\mu$, since each is obtained from a different, incompatible measurement at the slits, and its singlet weight becomes $-\mu/2$. The negativity thus measures how far correlations in time exceed those possible in space, and this excess is greatest for undisturbed evolution.

It remains to show that, in general, maximising the negativity singles out unitary evolution. This follows from a bound, which we prove in Appendix~A: for every state $\rho$, whatever its rank, and every channel $\mathcal E$ in dimension $d$,
\begin{equation}
    \mathcal{N}\leq\frac{d-1}{2},\quad\text{with equality if and only if } \mathcal{E}\text{ is unitary.}
    \label{eq:negbound}
\end{equation}
Its equality condition states precisely that the final state of the environment is independent of the input (see Appendix A). In the interferometer this is seen directly. As $\mu$ decreases, the environment states become more distinguishable and the negativity falls. Its maximum, $\tfrac12$, is reached only at $\mu=1$, where $K_2$ vanishes and the evolution is unitary. Maximising the negativity subject only to path preservation therefore returns undisturbed propagation.

Maximal negativity also identifies which unitary has occurred, because the evolution is written into the PDM. For unitary dynamics,
\begin{equation}
    |R|=\tfrac12\big(\rho\otimes\mathds{1}+\mathds{1}\otimes U\rho U^\dagger\big),\qquad 
    \Gamma=\mathcal{J}[U].
    \label{eq:unitarysign}
\end{equation}
Within the unitary sector, the modulus is fixed by the states at the two times, while the sign supplies the unitary connecting them. When $\rho$ is not of full rank, $|R|$ has a kernel, on which $\mathrm{sgn}\,R$ vanishes and $J[U]$ is its natural extension to an operator that squares to the identity. At $\mu=1$, for instance, $R=\tfrac12\,\mathrm{SWAP}$, and its sign, $\mathcal{J}[\mathds{1}]$, represents free propagation.

This conclusion is not an artefact of the incoherent source. For a coherent source, the entropy and the mutual information are no longer independent of the channel, but both favour decoherence, while the negativity remains maximal only at $\mu = 1$. We explore this point further in Appendix~C.

The double slit generalises directly. For a thermal state, energy conservation rules out transitions between levels. The environment can then record at most the energy, which multiplies each coherence $|n\rangle\langle m|$ by an overlap $c_{nm}$. Each pair of levels is then a double slit with $c_{nm}$ in place of $\mu$: the entropy and the mutual information remain $S(\rho)$, while maximal negativity requires $|c_{nm}|=1$, and hence $U=\sum_n e^{-i\varphi_n}|n\rangle\langle n|$, which for a qubit is $e^{-i\theta H}$. For the harmonic oscillator, whose negativity diverges under unitary evolution, the argument applies pair by pair (see Appendix D).

So far, we've shown that maximal negativity fixes the evolution between two times; for a law of motion, it must hold over many times. If the negativity is maximal between the first time and every later one, the environment never acquires a record of the system, so the evolution is Markovian and the inferred unitaries compose. Time-independent constraints, together with Jaynes' requirement that the inference inherit the symmetries of the constraints~\cite{jaynes1968}, make the composition law a continuous one-parameter group, $W(\tau)=e^{-iK\tau}$. Energy conservation then gives $[K,H]=0$, and requiring that non-interacting systems be inferred to evolve independently, by a rule common to every system, fixes $K=H/\hbar$, so that
\begin{equation}
  i\hbar\,\partial_\tau\psi=H\psi,
\end{equation}
where $\hbar$, like $k_B$ in Jaynes' construction, is a universal constant that converts energy into the conjugate variable, here a frequency. The dynamics is therefore inferred, like the states, but from maximal negativity rather than maximum entropy, supplemented by the consistency requirements on which Jaynes' method itself rests. Maximal negativity can also be replaced by composition. If the evolution is instead assumed to compose, and nothing is known about the environment, independence excludes every dephasing rate, so that composition and maximal negativity imply each other (as shown in Appendix~B).

\section{Outlook}
In summary, we have extended Jaynes' inference from states at a single time to correlations across time. The entropy fixes the states at each time but, because eigenvalues of opposite sign cancel in it, does not single out the evolution between them, and maximising it over genuine PDMs favours decoherence. The negativity does single it out: we have shown that it is maximal if and only if the evolution is unitary, that is, when the environment acquires no record of the system. Inference across time therefore rests on two principles: maximal negativity selects the dynamics, and maximum entropy, which on unitary processes reduces to Jaynes' principle, selects the state. Over many times, maximal negativity, together with energy conservation, invariance under time translation and the independence of non-interacting systems, yields the Schr\"odinger equation, with $\hbar$ playing the role that $k_B$ plays in Jaynes' construction. This structure also clarifies the link between temperature and imaginary time behind the Wick rotation. For a thermal state evolving unitarily, the modulus of the PDM, $\tfrac12(\rho\otimes\mathds 1+\mathds 1\otimes\rho)$, averages the Boltzmann factors at the two times, and its sign, $\mathrm{SWAP}\,e^{-it(H\otimes\mathds 1-\mathds 1\otimes H)/\hbar}$, is a Boltzmann factor in imaginary time. The two orderings in the PDM are related by the Kubo--Martin--Schwinger shift $t\to t+i\hbar\beta$~\cite{kubo1957,martin1959} only when $K=H/\hbar$, so the correspondence $\beta\leftrightarrow it/\hbar$ holds precisely for the dynamics that the inference selects. Unitarity thus becomes a statement about information rather than a postulate, and the law of motion, like the Gibbs state, is inferred rather than assumed.

Several questions remain open, two of which we highlight. The first is the choice of quantum state over time. Our results rely on the PDM, whose negativity takes the same value for every unitary process and every initial state; whether other quantum states over time share this property, and whether it could serve as an axiom alongside those that already single out the PDM~\cite{lieng2023}, remains open.

The second concerns open systems. Applied to a system together with its environment, in the spirit of the 'Church of the higher Hilbert space', the inference gives unitary evolution of the whole, and the PDM of the system is its marginal, obtained by tracing out the environment at every time. Its negativity is reduced by exactly the which-path information the environment acquires: for the double slit, $\mathcal N=\tfrac12\sqrt{1-D^2}$, with $D$ the distinguishability of the environment's records~\cite{englert1996}. For the system alone, the inference yields decoherence only when information about the environment is supplied; otherwise it returns unitary evolution. Whether energy exchange with the environment can be inferred in the same way remains open. Nonlinear and non-Hermitian generalisations of the Schr\"odinger equation fit the same picture, each giving up one step of the derivation (see Appendix B).

Finally, we highlight that a natural next step is to test these results experimentally. Since the PDM can be reconstructed from sequential Pauli measurements, both the negativity and the spacetime entropy are accessible in the laboratory. An interferometer with an incoherent source and a tunable which-path coupling would allow one to follow the negativity as the coherence of the propagation is varied, while the entropy and the mutual information remain unchanged. More broadly, maximal negativity could be tested as an inference rule, by comparing the correlations it predicts from a partial set of two-time measurements with those observed. We intend to pursue these directions in future work, in the hope that they will clarify how much of quantum dynamics, like equilibrium statistical mechanics, can be derived from inference.

\textbf{Acknowledgements.} VV’s research is supported by the Gordon and Betty Moore and Templeton Foundations, and by the Conjecture Institute. We thank James Fullwood for insightful comments on an earlier version of this manuscript.
\bibliographystyle{apsrev4-2}
\bibliography{references}
\onecolumngrid
\section*{Supplementary Material}
\appendix
\section{Maximal negativity selects unitary evolution}
We show that $\mathcal N\le(d-1)/2$ for every state $\rho$ and channel $\mathcal E$ on $\mathbb C^d$, with equality if and only if $\mathcal E$ is unitary. Writing $\mathcal E(X)=\sum_aK_aXK_a^\dagger$, with $K_a$ the action on the system when the environment ends in $|a\rangle$, gives $\mathcal J[\mathcal E]=\sum_a(\mathds 1\otimes K_a)\,\mathrm{SWAP}\,(\mathds 1\otimes K_a^\dagger)$ i.e. an incoherent sum of branches, each consisting of free propagation followed by $K_a$. Since $(\rho\otimes\mathds 1)\mathrm{SWAP}=\mathrm{SWAP}(\mathds 1\otimes\rho)$, the PDM may be decomposed as $R=\tfrac12(X+X^\dagger)$ with
\begin{equation}
  X=(\rho\otimes\mathds 1)\,\mathcal J[\mathcal E]=\mathrm{SWAP}\sum_aA_aB_a,\qquad 
  A_a=K_a\otimes\rho^{1/2},\quad B_a=\mathds 1\otimes\rho^{1/2}K_a^\dagger .
\end{equation}
The triangle inequality, $\|Y\|_1=\max_W|\mathrm{Tr}\,WY|$ over unitaries $W$, and the Cauchy-Schwarz inequality, applied within and then across branches, give
\begin{equation}
  \mathrm{Tr}|R|\le\|X\|_1\le\sum_a\|A_a\|_2\|B_a\|_2=d\sum_a\sqrt{p_aq_a}\le d ,
\end{equation}
where $p_a=\mathrm{Tr}[K_a\rho K_a^\dagger]$ and $q_a=\mathrm{Tr}[K_aK_a^\dagger]/d$ are the probabilities of branch $a$ for the actual input and for a completely random one. As $\mathrm{Tr}|R|=1+2\mathcal N$, the bound follows. Every unitary saturates the bound. In this case, $R$ is a positive operator, $M=\tfrac12(\rho\otimes\mathds 1+\mathds 1\otimes U\rho U^\dagger)$, multiplied by a commuting operator $\mathcal J[U]$ that squares to the identity. It follows that $|R|=M$, so that $\mathrm{Tr}|R|=\mathrm{Tr}\,M=d$, and that $\mathrm{sgn}\,R=J[U]$ on the support of $R$.

Conversely, suppose that $\mathrm{Tr}|R|=d$, so that every inequality in Eq.~(A2) is an equality. Equality in the last step, $\sum_a\sqrt{p_aq_a}=1$, requires $p_a=q_a$ for every $a$, so a branch that never occurs for the input, $p_a=0$, has $K_a=0$. For the remaining branches, let $W$ be a unitary with $\|X\|_1=\big|\sum_a\mathrm{Tr}\,WA_aB_a\big|$, which exists because SWAP is unitary. Equality in the triangle inequality requires the terms $\mathrm{Tr}\,WA_aB_a$ to share a phase, which we absorb into $W$, and equality in the Cauchy--Schwarz inequality then requires $B_a=c_aA_a^\dagger W^\dagger$ with $c_a\ge0$. Since $\|A_a\|_2^2=d\,q_a$ and $\|B_a\|_2^2=d\,p_a$, $c_a=\sqrt{p_a/q_a}=1$, so $B_a=A_a^\dagger V$ with $V=W^\dagger$ common to all branches. Then $B_aB_b^\dagger=A_a^\dagger A_b$, i.e. $\mathds 1\otimes\rho^{1/2}K_a^\dagger K_b\rho^{1/2}=K_a^\dagger K_b\otimes\rho$. Tracing out the second factor gives, whatever the rank of $\rho$,
\begin{equation}
  K_a^\dagger K_b=\mathrm{Tr}\big[\rho K_a^\dagger K_b\big]\,\mathds 1 ,
\end{equation}
so all Kraus operators are proportional to one unitary and $\mathcal E(X)=UXU^\dagger$. The environment's final state, $\mathrm{Tr}[K_a\rho K_b^\dagger]=\mathrm{Tr}[\rho K_b^\dagger K_a]$, is then independent of the input: the bound is saturated if and only if the environment acquires no record of the system, leaving it in a product state with the system (see Appendix B). For $d=2$, 
$\mathcal N\le\tfrac12$, which the double slit reaches only at $\mu=1$; infinite dimension is treated in Appendix D.

\section{A law of motion from maximal negativity}
For two times, Sec.~IV showed that maximal negativity and energy conservation select a unitary diagonal in the energy basis, $U=\sum_ne^{-i\varphi_n}|n\rangle\langle n|$, with arbitrary phases. A law of motion further requires that evolutions over successive intervals compose, that the rule be time independent, and that the frequencies be fixed. For measurements at times $t_1<\dots<t_n$, the PDM treats each time as a separate subsystem,
\begin{equation}
  R_{1\cdots n}=\frac{1}{2^n}\sum_{i_1,\dots,i_n}\langle\sigma_{i_1},\dots,\sigma_{i_n}\rangle\,
  \sigma_{i_1}\otimes\cdots\otimes\sigma_{i_n},
\end{equation}
with $\sigma_0=\mathds 1$ denoting no measurement. Tracing out a time leaves the PDM of a system not measured then, so each two-time marginal is the PDM of the process between those times, to which Appendix~A applies. We take the system to be initially uncorrelated with its environment.

If the process from $t_0$ to $t$ saturates the negativity bound, $K_a=c_aV(t)$, and the system and environment are left in the product $V(t)|\psi\rangle\otimes|e(t)\rangle$, with $|e(t)\rangle$ independent of the input. If the bound is also saturated up to $s>t$, the joint evolution maps $V(t)|\psi\rangle|e(t)\rangle$ to $V(s)|\psi\rangle|e(s)\rangle$ for every $\psi$, so the intermediate process is the unitary
\begin{equation}
  U(s,t)=V(s)V(t)^\dagger,\qquad U(s,t)\,U(t,r)=U(s,r),
\end{equation}
and the evolution is Markovian. The bound must hold at every intermediate time: a swap followed by a swap back is unitary end to end, yet the intermediate process has $\mathcal N=0$ and is not described by any channel.

Maximum entropy does not fix the family $V(t)$, since $V(t)\to Y_tV(t)$ changes the multi-time PDM only by local unitaries, leaving $S$, $I$ and $\mathcal N$ unchanged. Following Jaynes, we require the inference to share the symmetries of the constraints~\cite{jaynes1968}. These are invariant under time translation, so $U(t+\tau,t)=W(\tau)$ with $W(\tau_1+\tau_2)=W(\tau_2)W(\tau_1)$, and by continuity
\begin{equation}
  W(\tau)=e^{-iK\tau},\qquad K=K^\dagger .
\end{equation}
Energy conservation over every interval, for a thermal $\rho$, gives $W(\tau)^\dagger HW(\tau)=H$, so for a nondegenerate spectrum $K=f(H)$. The stationary states are then fixed, but the frequencies are not: $e^{-iH^2\tau}$, for instance, satisfies every condition imposed so far. For two non-interacting systems, $H=H_1\otimes\mathds 1+\mathds 1\otimes H_2$, a nonlinear $f$ introduces a coupling, such as $2H_1\otimes H_2$ for $f(E)=E^2$, which is excluded by the requirement, already used to single out the entropy~\cite{shorejohnson1980}, that inference introduce no correlations beyond those imposed. Then
$f(E_1+E_2)=f(E_1)+f(E_2)+c$, whose continuous solutions are affine, so that, up to a global phase,
\begin{equation}
  W(\tau)=e^{-iH\tau/\hbar},\qquad i\hbar\,\partial_\tau\psi=H\psi .
\end{equation}
Here $\hbar$ converts energy into frequency, as $k_B$ converts it into temperature in Jaynes' construction; the inference cannot supply its value, which carries units, but a single measurement fixes it for every system. This fixes the rate of the qubit's evolution and, for the harmonic oscillator, gives $U^\dagger aU=e^{-i\omega\tau}a$, so that its linear dynamics need not be postulated. Whereas the usual derivation of the Schr\"odinger equation postulates unitarity and the identification $K=H/\hbar$, here both are inferred. Besides independence, the argument uses a nondegenerate spectrum, so that $[K,H]=0$ implies $K=f(H)$, continuity of $f$, and universality, that the rule $f$ is the same for every system. Independence of a single pair of systems would allow each its own generator; universality is what makes the inferred dynamics a law.

Three assumptions remain: the Hamiltonian, the value of $\hbar$, and maximal negativity between the first time and each later one. The last can be replaced by composition. If the channels form a continuous semigroup, $\mathcal E_{\tau_1+\tau_2}=\mathcal E_{\tau_2}\circ\mathcal E_{\tau_1}$, each conserving energy for a thermal input, then each multiplies the coherences by $c_{nm}(\tau)$
(see Sec.~IV), and composition gives
\begin{equation}
  c_{nm}(\tau)=e^{-\Gamma_{nm}\tau},\qquad \Gamma_{nm}=\gamma_{nm}+i\,\omega_{nm},
  \label{eq:semigroupcoh}
\end{equation}
with $\gamma_{nm}\ge0$ the dephasing rate of the pair~\cite{lindblad1976,gks1976}. If nothing is known about the environment, the rates can depend only on the energies, through a rule common to every system, $\Gamma_{nm}=g(E_n,E_m)$. Independence of non-interacting systems, whose joint levels have energies $E_n+E'_{n'}$, then requires
\begin{equation}
  g(x+x',\,y+y')=g(x,y)+g(x',y'),
  \label{eq:cauchy2}
\end{equation}
whose continuous solutions are linear, $g(x,y)=ax+by$. Unchanged populations give $b=-a$, and Hermiticity, $c_{mn}=c_{nm}^*$, makes $a$ imaginary, so that
\begin{equation}
  \Gamma_{nm}=\frac{i\,(E_n-E_m)}{\hbar},\qquad
  \mathcal E_\tau(X)=e^{-iH\tau/\hbar}\,X\,e^{iH\tau/\hbar}:
  \label{eq:nodephasing}
\end{equation}
every dephasing rate vanishes. Dephasing is quadratic in energy differences, and $(\Delta_A+\Delta_B)^2$ contains a cross term $2\Delta_A\Delta_B$, a fluctuation shared by systems meant to be independent; independent dephasing, $\gamma_A\Delta_A^2+\gamma_B\Delta_B^2$, is not a function of the total energies and requires knowing which environment couples to which part. Thus, if the inference rule is universal, depends only on the energies and introduces no structure specific to the environment of each subsystem, dephasing is excluded, and decoherence enters only through such information. Under these assumptions, maximal negativity and composition imply each other. Whether either follows from a variational problem over many times remains open.

Each familiar generalisation of the Schr\"odinger equation corresponds to relaxing one step of this derivation. Non-Hermitian generators cannot attain maximal negativity; they arise below it, for instance as the no-jump evolution of an open system, generated by $H-\tfrac i2\sum_kL_k^\dagger L_k$. Generators nonlinear in $H$ are excluded by independence. Evolution nonlinear in the state lies outside the PDM, which is defined for linear processes, and is known to permit signalling~\cite{gisin1990,polchinski1991}, while mean-field equations such as the Gross--Pitaevskii equation describe linear many-body dynamics and fall within the framework when the many-body system is treated as a whole.

\section{The generalised double slit experiment}
\begin{figure}
    \includegraphics[width=1\textwidth]{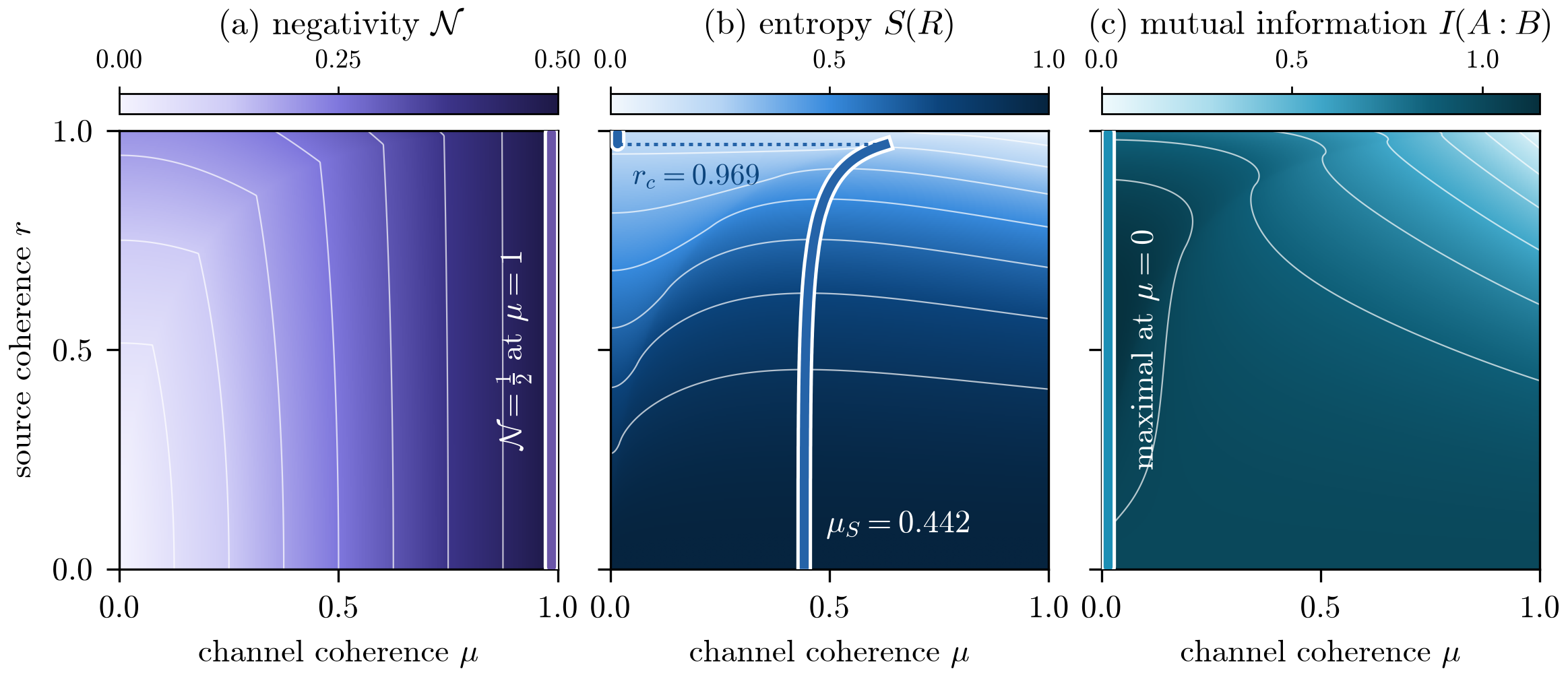}
    \caption{Coherent-source double slit, $\rho=\tfrac12(\mathds 1+r\sigma_x)$, over the plane of channel coherence $\mu$ and source coherence $r$. Highlighted lines mark, for each $r$, the channel at which each quantity is maximal. (a) The negativity is maximal, $\mathcal N=\tfrac12$, at $\mu=1$ for every source; the corners in its contours mark where a second eigenvalue, $\lambda^+_-$, becomes negative. (b) The entropy is maximal at partial decoherence. Its maximum starts at $\mu_S=0.442$ as $r\to0$, where the entropy becomes independent of $\mu$, bends towards more coherent channels, and jumps to $\mu=0$ (dotted) beyond $r_c=0.969$. (c) The mutual information is maximal for a complete which-path measurement, $\mu=0$, for every $r>0$.}
\end{figure}
We now consider a coherent source, $\rho=\tfrac12(\mathds 1+r\sigma_x)$ with $r\in[0,1]$ and compare the dependence of the negativity, the entropy and the mutual information on the coherence of the channel. Noting the form of the PDM representing this process,
\begin{equation*}
    R =  \frac{1}{4}[1 + r (\sigma_x \otimes \mathds{1}) + r\mu(\mathds{1}\otimes \sigma_x ) + \mu (\sigma_x \otimes \sigma_x + \sigma_y \otimes \sigma_y) + \sigma_z \otimes \sigma_z],
\end{equation*}
and the eigenvalues for the general case
\begin{align*}
    \lambda_\pm^+ = \frac{1}{4}[(1+\mu) \pm \sqrt{(1-\mu)^2 + r^2(1+\mu)^2}], \qquad
    \lambda_\pm^- = \frac{1}{4}[(1-\mu) \pm \sqrt{(1
    +\mu)^2 + r^2(1-\mu)^2}],
\end{align*}
we find the negativity is given by
\begin{equation}
    \mathcal{N}(r,\mu) = \frac{1}{4}[\sqrt{(1+\mu)^2 + r^2(1-\mu)^2}-(1-\mu)] + \frac{1}{4}\max (0, \sqrt{(1-\mu)^2 + r^2(1+\mu)^2} - (1+\mu)).
\end{equation}
Inspecting the above expression, we note that since $\sqrt{(1+\mu)^2 + r^2(1-\mu)^2} \geq 1+\mu$, then the first term alone is at least $\frac{\mu}{2}$. The total negativity can therefore be split into separate contributions from the channel and the source
\begin{equation}
    \mathcal{N}(r,\mu) = \frac{\mu}{2} + \Delta(r,\mu) \quad \ge\frac{\mu}{2},\quad\text{with equality iff } r=0 \text{ or } \mu=1,
\end{equation}
where
\begin{equation}
  \Delta(r,\mu)=\tfrac14\Big[\sqrt{(1+\mu)^2+r^2(1-\mu)^2}-(1+\mu)\Big]
  +\tfrac14\max\Big(0,\ \sqrt{(1-\mu)^2+r^2(1+\mu)^2}-(1+\mu)\Big).
\end{equation}
The first term of Eq.~(C2) is the channel contribution, which captures the coherence the channel transmits from the slits to the screen; the second is an imprint of the source coherence that the environment destroys by recording the path. The second term vanishes for an incoherent source ($r=0$), and for perfect transmission ($\mu = 1$, where $\mathcal{N}$ is already maximal).

Three properties of the negativity follow from Eq.~(C1).

\textit{(i) The negativity increases with the coherence of the channel.} When only $\lambda^-_-$ is negative, differentiating Eq.~(C1) gives
\begin{equation}
  \frac{\partial\mathcal N}{\partial\mu}=\frac14\left[1+\frac{(1+\mu)-r^2(1-\mu)}
  {\sqrt{(1+\mu)^2+r^2(1-\mu)^2}}\right]>0 ,
\end{equation}
since the numerator of the fraction is smaller in magnitude than the denominator. When $\lambda^+_-$ is also negative, which requires strong decoherence, $r^2(1+\mu)^2>4\mu$, the negativity is a sum of Euclidean norms of vectors linear in $\mu$, and is therefore convex; being also even in $\mu$, it is non-decreasing for $\mu\geq0$.

\textit{(ii) It is maximal only for unitary propagation.} At $\mu=1$ the source contribution vanishes and $\mathcal N=\tfrac12$ for every $r$. Since Eq.~(24) is saturated only by unitary channels, this maximum is attained only for $\mu=1$, regardless of the source coherence.

\textit{(iii) It does not vanish under a complete which-path measurement.} 
At $\mu=0$,
\begin{equation}
  \mathcal N=\tfrac12\big(\sqrt{1+r^2}-1\big),
\end{equation}
which is positive for $r>0$. This residual negativity is due entirely to the source. In space, perfect correlation in $\sigma_z$ forbids coherence in either marginal; across time it does not, since $\sigma_x$ and $\sigma_z$ are measured on the same system. A coherent source with preserved path therefore always yields a non-spatial PDM, even when the channel destroys all coherence. The presence of negativity does not certify coherent propagation; coherent propagation is identified by maximal negativity alone.

The entropy, by contrast, does not single out unitary propagation. For unitary propagation, $\mu=1$, the eigenvalues are $\{\pm\tfrac12,\tfrac{1\pm r}{2}\}$, the pair $\pm\tfrac12$ cancels, and $S(R)=S(\rho)$ is simply the entropy of the source. For $\mu<1$, expanding the eigenvalues to second order in $r$ gives
\begin{equation}
  S(R)=1-r^2f(\mu)+O(r^4),\qquad f(\mu)=\frac{(1+3\mu^2)\log_2(1/\mu)}{4(1-\mu^2)} .
\end{equation}
Source coherence lowers the entropy for every channel, but least at $\mu_S=0.442$, where $f$ is minimal. The entropy is therefore no longer indifferent to the channel, but it favours partial decoherence, not unitary propagation. As $r$ increases the preferred value of $\mu$ rises, and beyond $r_c=0.969$ it jumps to complete decoherence, $\mu=0$. A principle based on entropy alone would thus infer decoherence where none need occur, and the same is true of the mutual information.

For the mutual information, the marginals are the source $\rho$ and the state at the screen $\mathcal E_\mu(\rho)$, so that
\begin{equation}
  I(A\!:\!B)=H\big(\tfrac{1+r}{2}\big)+H\big(\tfrac{1+r\mu}{2}\big)-S(R),
\end{equation}
where $H$ is the binary entropy. Decoherence raises the entropy of the screen by more than it changes $S(R)$, which is not monotonic in $\mu$ and rises with decoherence near $r=1$, so $I$ decreases monotonically with $\mu$ for every $r>0$ and is largest for a complete which-path measurement.

The entropy and the mutual information thus respond to a coherent source by favouring decoherence. The negativity remains the only quantity whose maximum selects unitary propagation, for every source.

\section{The harmonic oscillator}

In infinite dimension, the bound of Eq.~(24) no longer discriminates between processes: for $H=\hbar\omega(a^\dagger a+\tfrac12)$, free evolution correlates every pair of levels perfectly across time, and every unitary has $\mathrm{Tr}|R|=\infty$. Energy conservation resolves this by splitting the oscillator into pairs of levels. For a thermal state, 
$p_n=(1-q)q^n$ with $q=e^{-\beta\hbar\omega}$, the mean squared energy change
\begin{equation}
  \mathrm{Tr}\big[R\,(H\otimes\mathds 1-\mathds 1\otimes H)^2\big]=\sum_{n,m}p_n\,P(m|n)\,(E_m-E_n)^2
\end{equation}
vanishes only if no level makes a transition. Energy may still be observed by the environment, $|n\rangle|e\rangle\mapsto|n\rangle|e_n\rangle$, in which case each coherence $|n\rangle\langle m|$ acquires a factor $c_{nm}=\langle e_m|e_n\rangle$, whose magnitude reflects how much the environment has learned and whose phase carries the evolution. The oscillator therefore decomposes into double slits, one for each pair of levels, with $c_{nm}$ in place of $\mu$, so that
\begin{equation}
  \mathcal N=\sum_{n<m}(p_n+p_m)\,\mathcal N_{nm},\qquad \mathcal N_{nm}=\tfrac12|c_{nm}|\le\tfrac12,
  \qquad S(R)=I(A\!:\!B)=S(\rho).
\end{equation}
Unlike the entropy and the mutual information, the negativity responds to the coherences, and its maximum in every pair requires $|c_{nm}|=1$, i.e. a unitary $U=\sum_ne^{-i\varphi_n}|n\rangle\langle n|$. The divergence is thus the signature of unitarity: it requires every level to stay coherent with all 
others, and any decoherence, such as phase diffusion, $c_{nm}=e^{-\gamma(n-m)^2/2}$, removes the 
distant coherences and leaves a finite negativity. At maximal negativity the modulus of $R$ is set by 
the thermal state, the sign by the dynamics, $\Gamma=\mathcal J[U]$. The phases become equally spaced over many times (see Appendix B), giving harmonic motion, $x(\tau)=x\cos\omega\tau+p\sin\omega\tau$, so that position and momentum are transmitted exactly from one time to the next, which the uncertainty principle forbids for two oscillators in space~\cite{zhang2020}.

For Gaussian channels, energy conservation alone already selects free evolution. A channel that preserves every level preserves every thermal state, and so must be a noiseless rotation. The negativity is then needed only to exclude non-Gaussian decoherence, such as phase diffusion. Energy conservation is nonetheless essential to the argument. Without it, noise added to one quadrature leaves the other transmitted exactly, which already gives $\mathcal N=\infty$ for a process that is not unitary; with it, the negativity splits into contributions from individual pairs of levels, each the negativity of a double slit and bounded by $\tfrac12$, so that maximality can be imposed pair by pair on the lowest $K$ levels, which energy-conserving processes leave invariant, before the limit $K\to\infty$ is taken.
\end{document}

%% file: decoherence-channel.tikz
%
%
%
%
\begin{tikzpicture}[
    font=\small,
    >={Latex[length=4pt,width=3pt]},
    wall/.style     = {draw, line width=0.4pt, preaction={fill=white},
                       pattern=north east lines},
    beam/.style     = {line width=0.7pt},
    midarrow/.style = {postaction={decorate},
                       decoration={markings, mark=at position #1 with {\arrow{>}}}},
    coupling/.style = {line width=0.5pt, decorate,
                       decoration={snake, amplitude=1.2pt, segment length=4pt,
                                   pre length=1pt, post length=1pt}},
  ]

  \def\dcMu{0.5}         
  \def\dcTint{35}        

  \colorlet{dcPathZero}{black}                 
  \colorlet{dcPathOne}{black}                  
  \definecolor{dcCoherence}{RGB}{106,61,154}   
  \colorlet{dcSource}{dcCoherence}             
  \pgfmathtruncatemacro{\dcTintOut}{round(\dcMu*\dcTint)}
  \colorlet{dcCohIn}{dcCoherence!\dcTint}      
  \colorlet{dcCohOut}{dcCoherence!\dcTintOut}  

  \def\dcSlitY{1.4}      
  \def\dcGap{0.16}       
  \def\dcWallW{0.1}      
  \def\dcTop{2.4}        
  \def\dcScreenX{7.85}   
  \def\dcEnvX{3.6}       
  \def\dcAxisY{-3.1}     
  \def\dcMuY{-4.2}       
  \coordinate (src) at (-3,0);
  \coordinate (hit) at (\dcScreenX-\dcWallW,0);
  \coordinate (p0) at (0, \dcSlitY);  \coordinate (p1) at (0,-\dcSlitY);
  \coordinate (a0) at (2.5, 1.46);    \coordinate (a1) at (2.5,-1.46);
  \coordinate (b0) at (5.4, 0.95);    \coordinate (b1) at (5.4,-0.95);

  \fill[dcSource!\dcTint] (src) -- (p0) -- (p1) -- cycle;
  \draw[dcSource, line width=0.6pt] (p0) -- (src) -- (p1);
  \filldraw[fill=dcSource, draw=dcSource!60!black, line width=0.4pt]
    (src) circle (2pt);
  \node[anchor=north] at (-3.15,-0.55)
    {$\rho = \tfrac{1}{2}\bigl(\mathds{1} + \textcolor{dcCoherence}{r}\,\sigma_x\bigr)$};

  \begin{scope}
    \clip (p0) .. controls (a0) and (b0) .. (hit)
               .. controls (b1) and (a1) .. (p1) -- cycle;
    \fill[dcCohIn] (0,-2) rectangle (\dcEnvX-0.6,2);
    \shade[left color=dcCohIn, right color=dcCohOut]
      (\dcEnvX-0.61,-2) rectangle (\dcEnvX+0.81,2);
    \fill[dcCohOut] (\dcEnvX+0.8,-2) rectangle (\dcScreenX,2);
  \end{scope}

  \path[wall] (-\dcWallW, \dcSlitY+\dcGap) rectangle (\dcWallW, \dcTop);
  \path[wall] (-\dcWallW,-\dcSlitY+\dcGap) rectangle (\dcWallW, \dcSlitY-\dcGap);
  \path[wall] (-\dcWallW,-\dcTop)          rectangle (\dcWallW,-\dcSlitY-\dcGap);
  \node[above=2pt] at (0,\dcTop) {$A$};
  \node[left=3pt, text=dcPathZero] at (-\dcWallW, \dcSlitY+0.33) {$\lvert 0\rangle$};
  \node[left=3pt, text=dcPathOne]  at (-\dcWallW,-\dcSlitY-0.33) {$\lvert 1\rangle$};

  \node[draw, fill=white, line width=0.5pt, minimum width=2.1cm,
        minimum height=1cm, inner sep=3pt, align=center] (env) at (\dcEnvX,0)
    {environment\\ $\langle e_0\vert e_1\rangle = \mu$};

  \draw[beam, dcPathZero, midarrow=0.78, name path=beam0]
    (p0) .. controls (a0) and (b0) .. (hit);
  \draw[beam, dcPathOne, midarrow=0.78, name path=beam1]
    (p1) .. controls (a1) and (b1) .. (hit);

  \path[name path=probeUp]   (env.north) -- ++(0, 1.5);
  \path[name path=probeDown] (env.south) -- ++(0,-1.5);
  \path[name intersections={of=beam0 and probeUp,   by=c0}];
  \path[name intersections={of=beam1 and probeDown, by=c1}];
  \draw[coupling, dcPathZero] (env.north) -- (c0);
  \draw[coupling, dcPathOne]  (env.south) -- (c1);
  \path (env.north) -- (c0)
    node[midway, left=3pt, text=dcPathZero] {$\lvert e_0\rangle$};
  \path (env.south) -- (c1)
    node[midway, left=3pt, text=dcPathOne] {$\lvert e_1\rangle$};

  \begin{scope}
    \clip (\dcScreenX-\dcWallW,-\dcTop) rectangle (\dcScreenX+\dcWallW,\dcTop);
    \foreach \i in {0,...,119} {
      \pgfmathsetmacro{\dcY}{-\dcTop + \i*0.04}
      \pgfmathtruncatemacro{\dcI}{round(85*exp(-((\dcY)*(\dcY))/2.89)
                                   *(1 + \dcMu*cos(360*(\dcY)/0.45))/2)}
      \fill[fill=dcCoherence!\dcI]
        (\dcScreenX-\dcWallW,\dcY) rectangle (\dcScreenX+\dcWallW,\dcY+0.045);
    }
  \end{scope}
  \draw[line width=0.4pt]
    (\dcScreenX-\dcWallW,-\dcTop) rectangle (\dcScreenX+\dcWallW,\dcTop);
  \node[above=2pt] at (\dcScreenX,\dcTop) {$B$};

  \begin{scope}[every node/.style={anchor=base west}]
    \node at (8.3, 1.25) {\makebox[1.6em][l]{$\sigma_z$}which path};
    \node at (8.3, 0.80) {\makebox[1.6em][l]{$\sigma_x$}interference};
    \node at (8.3,-0.15) {$\langle \sigma_z, \sigma_z \rangle = 1$};
    \node at (8.3,-0.60) {(path preserved)};
  \end{scope}

  \draw[->, line width=0.5pt] (-0.5,\dcAxisY) -- (8.7,\dcAxisY) node[right] {$t$};
  \foreach \x/\lab in {0/A, \dcScreenX/B} {
    \draw[line width=0.5pt] (\x,\dcAxisY+0.08) -- (\x,\dcAxisY-0.08);
    \node[below=2pt] at (\x,\dcAxisY-0.08) {$t_{\lab}$};
  }
  \draw[line width=0.5pt, decorate, decoration={brace, amplitude=5pt, raise=4pt}]
    (0,\dcAxisY) -- (\dcScreenX,\dcAxisY)
    node[midway, above=10pt] {$\mathcal{E}_\mu$};

  \pgfmathsetmacro{\dcMuX}{1.4 + 5*\dcMu}
  \shadedraw[left color=white, right color=dcCohIn,
             draw=black!70, line width=0.4pt]
    (1.4,\dcMuY-0.08) rectangle (6.4,\dcMuY+0.08);
  \draw[line width=0.6pt] (\dcMuX,\dcMuY-0.08) -- (\dcMuX,\dcMuY+0.08);
  \fill (\dcMuX,\dcMuY-0.1) -- ++(-0.07,-0.13) -- ++(0.14,0) -- cycle;
  \node[above=2pt, font=\footnotesize] at (3.9,\dcMuY+0.08) {coherence transmitted};
  \node[left=3pt]  at (1.4,\dcMuY) {$\mu = 0$};
  \node[right=3pt] at (6.4,\dcMuY) {$\mu = 1$};
  \node[below=3pt, align=center, font=\footnotesize] at (1.4,\dcMuY-0.08)
    {which-path\\ measurement};
  \node[below=3pt, align=center, font=\footnotesize] at (6.4,\dcMuY-0.08)
    {unitary\\ propagation};

\end{tikzpicture}